\documentclass[preprint,12pt]{elsarticle}

\usepackage{amssymb}
\usepackage{amsmath}

\journal{Chaos, Solitons and Fractals}

\begin{document}

\begin{frontmatter}



\title{Consequences of information advantage in decision
models and the social benefits in privacy}


\author[1]{Izat B Baybusinov\corref{cor1}}
\ead{baybusinov@buaa.edu.cn}

\author[1]{Qiao Ke}
\author[2]{Hao Liu}
\author[3,4]{Xiaoqi Zhang}
\author[1]{Yi-Cheng Zhang}

\cortext[cor1]{Corresponding author}

\affiliation[1]{organization={International Research Center for Complexity Sciences, Hangzhou International Innovation Institute of Beihang University},
            city={Hangzhou},
            postcode={311115}, 
            country={China}}

\affiliation[2]{organization={School of Information Technology, Zhejiang Financial College},
            city={Hangzhou},
            postcode={310018}, 
            country={China}}

\affiliation[3]{organization={School of Finance and Economics, Henan Polytechnic University},
            city={Jiaozuo},
            state={Henan},
            country={China}}
\affiliation[4]{organization={Laboratory of Computation and Analytics of Complex Management Systems, Tianjin University},
            city={Tianjin},
            country={China}}

\begin{abstract}
We examine the information effects on collective decisions between independent interacting agents. We distinguish the information of an agent's own available actions from the information of the other agents' preferences and study an iterative negotiation process under restricted access to the latter. In this models information transmission reduces the social cost if the information about one's preferences is kept private. Access to another agent's preferences allows for strategic advantage. An agent can leverage it to improve its standing at the expenses of society.  As comparison we consider the minimal social cost solution, where the sum of all agents' costs is minimized.  In this framework we obtain qualitative results on the information effects on social costs and we find that a privacy constrained decentralized system can be effective in terms of the social cost. We believe the results provide a framework to measure the distinct effects of information availability and information asymmetry.
\end{abstract}




\end{frontmatter}



Individual decision-making can generate collective outcomes that are socially inefficient. When agents minimize their own costs without accounting for the externalities imposed on others, the resulting configuration may differ substantially from the minimum-social-cost solution. Coordination mechanisms can reduce this discrepancy, but their effectiveness depends on the information available to participating agents and on the incentives governing information disclosure. In this work, we investigate how information availability and information asymmetry influence decentralized collective decision-making. 

We find that agents are able to reach an efficient outcome through a process of bargaining\cite{Nash1950Bargaining} when we impose a privacy condition\cite{dranove2003more, todd2007much,gupta2025more,kshetri2014big,martin2017data}. With privacy agents cannot obtain information about an agent's capabilities unless told explicitly by the agent. In this framework  agents are bargaining under the total uncertainty of the other agents' capabilities\cite{zhang2021more,1990The,powell2004knowledge}. 

In the literature the problem of bargaining has been widely studied in terms of the Nash Equilibrium\cite{holt2004nash} and Pareto efficiency\cite{ventura2016pareto}. From the initial axiomatic approach of Nash\cite{Nash1950Bargaining} the interest shifted to find a sequential bargaining where rational agents reach an agreement under self interest\cite{osborne1998games}. Agents are rational, meaning they have full information of the bargaining and search for a stable solution where no agent has any interest to deviate from. This is done by a Bayesan inference\cite{white2008prudence} to account for uncertainty or by finding an optimal path of sequential bargains and its utility\cite{hazon2024negotiation}. 

In this paper we deviate from the standard literature in the search of a strategic advantage\cite{crawford1982strategic}. Instead we study how agents can reach an efficient solution by information transmission. We are interested in agents with only information about their own capabilities and that interact with others to reach a better solution by showing their own information. We show that agents reach a solution close to the Pareto efficient outcome\cite{ventura2016pareto}, a solution where no agents can further improve their cost. This approach has the advantage that information is defined as an analytic quantity and the agents' actions are based only on their own information. 

The basis of our bargaining is  a negotiation process\cite{anbarci1993noncooperative,baybusinov2022negotiation} or fallback bargaining\cite{brams2001fallback}. Agents iteratively share information about their own actions and find a solution that is preferable to the solution without the information transmission. We study the amount of information that is shared between agents to reach an efficient solution and, as benchmark, we compare the solution found to the minimum of the social cost, that is the minimum of the sum of all agents' costs. 

If the privacy condition is not fulfilled then the system loses its properties and strategic advantages are available. With asymmetric information\cite{akerlof1978market} an agent can leverage information about the other agents in this process and obtain a better configuration only for himself. The social cost increases instead.

We argue that information is divided into two types. The first type refers to the information about an agent's own actions meanwhile the second type refers to the information about the other agents. An increase of the first type is beneficial to society as it reduces the social cost, meanwhile an increase in the second type can be damaging to society as it can be leveraged for personal gain with an increase in the social cost. 

If we study the other limit, when all agents have full information about the system, we find the literature works, in particular the Coase theorem\cite{sutton1986non, farrell1987information}. In the assumptions of no transaction costs and perfect markets a bargaining process is shown to be Pareto efficient.  In this limit losses  are compensated, and an agent's self-interest is shown to align with Pareto efficient outcomes\cite{medema2020coase}. 
In our case agents with full information are able to observe whenever agents do bargain truthfully and the negotiation process we find an efficient solution for all agents as it is Pareto efficient. In practice this limit is hard to observe and so the Coase theorem application\cite{deryugina2021environmental}. 

We believe the findings may be relevant to other decentralized decision problems which may provide insights into the relationship between information, privacy and social cost.  The process may be  relevant to several research areas such as federated learning, decentralized systems, differential privacy, and autonomous artificial agents\cite{fi17040183,2010Boosting,9681681, manshaei2013game}. With the current development of artificial intelligence\cite{cao2020merging},  we find that decentralized bargaining may become more practical\cite{zhang2001happier}.

We divide the paper into four sections. In the first section, we consider a simple configuration of two agents which negotiate over a finite set of alternatives to reach an agreement. We describe the process of information transmission of the two agents and study its properties. Here we examine how asymmetric information affects the solution with qualitative results of the different regimes of the agents' information. In the limit of full information we find the Coase Theorem.
 
In the second section, we apply this reasoning to a two-player game theoretical setting, where agents have independent actions but want to collaborate. We examine how the negotiation leads to a solution close to the social cost and compute the average information transmission between the two agents. 

In the third section we evaluate the theoretical limits of improvement between individual actions and collaborative systems by comparing the social cost. We find the scaling relations as a function of the system size in these two systems. 

In the last section, we apply this framework to the matching problem\cite{fenoaltea2021stable} and propose a decentralized algorithm where agents can arrive at a solution close to the minimum of the social cost by iterative negotiation with the privacy condition.

\section{A Discrete Bargaining Problem}

Here we study the statistical properties of a discrete bargaining problem where two agents must collaborate to find an agreement among many. The number of agreements is finite and agents have limited information and know only some of them. The privacy condition is imposed and agent has information about the other costs or available alternatives. 

Our analysis builds on the negotiation process\cite{anbarci1993noncooperative, baybusinov2022negotiation}. In this process each agent takes turns proposing an alternative, starting from their best choice to the worst. As there is a finite number of alternatives, sooner or later a compromise is found. As both reduce their own payouts at each proposals an agreement is found when the current proposal is better than continuing the negotiation.

As an illustration, consider a seller $A$ and a buyer $B$ bargaining over an item. Each can show $N_A$ and $N_B$ alternatives, but usually the seller $A$ is better informed about the item than $B$ because of greater experience in selling that item, thus $N_A>N_B$. The two agents begin bargaining and each argument has a cost for both of them. The buyer may ask to provide the item free of charge to which the other agent may refuse as it costs nothing to terminate the negotiation. So each agent then presents arguments supporting its preferred price. Doing so consecutively, depending on their time limits and capabilities, the two agents can reach an agreement. The buyer $B$ can try to lower the price by saying that the item costs a certain market price, and the seller may respond by describing some interesting features and exquisite decorations that may persuade $B$ to accept a higher price.

In mathematical terms $A$ and $B$ are the agents and $x$ is a possible agreement. We associate a cost $U_A(x)$ for agent $A$ and a cost $U_B(x)$ for $B$ and, for example, the agreement $x$ can be interpreted as the sale price of an item or the outcome of a contract.
The set of possible solutions is defined by $S = \left \{(U_A(x), U_B(x)),\,\,\, x \in P_A \cup P_B \right\}$, where $P_A$ is the set of alternatives known to $A$ and $P_B$ is the set of known alternatives of $B$.	 The information available to each agent is defined as 
\begin{equation}
    I_A = \{ U_A(x) \,\,\, x\in P_A \} \quad 
    I_B = \{ U_B(x) \,\,\, x\in P_B \} .
\end{equation}
Here the privacy condition imposes that neither agent has access to the information of the other agent, that is $B$ has no access to $I_A$ and vice versa for $A$. 

Each agent will order their agreements based on their preferences, that is $A$ orders its alternatives by increasing cost
\begin{equation}
    x^A_{1}, x^A_2, .. ,x^A_{N_A} \rightarrow U_A(x^A_{1})<  .. < U_A(x^A_{N_A}) ,
\end{equation}
Similarly, B orders its alternatives by increasing cost for himself
\begin{equation}
    x^B_{1}, x^B_2, .. ,x^B_{N_B} \rightarrow U_B(x^B_{1})< .. < U_B(x^B_{N_B}) .
\end{equation}
Each agent proposes alternatives in the order specified by its preference list until they can agree to a common proposal. Without knowledge of the other's payouts, each proposal is acceptable and truthful. An irrelevant proposal has a non zero change of being accepted.  


The negotiation terminates when the current proposal is better than the next. We can describe the process by the negotiation time $t$ , which can be defined as the total number of proposals of the first agent. Note that the time of negotiation allows to compute all the solution's properties from the probability of the negotiation time $t$. We assume that the agents' costs are uncorrelated.

\begin{figure}
    \centering
    \includegraphics[width=.8\linewidth]{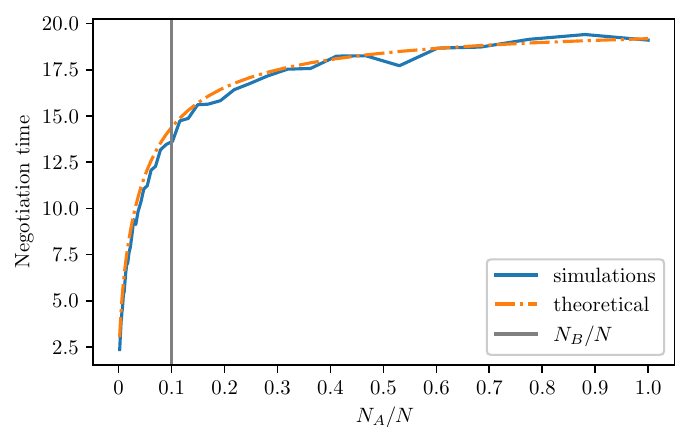}
    \caption{ Mean negotiation time as a function of the fraction of alternatives known to agent $A$, $N_A/N$. The system contains $N=5000$ alternatives, and each point is averaged over 1,000 realizations. Costs are sampled uniformly from $[0,1]$, and agent $B$ knows $N_B=500$ alternatives. The theoretical curve is calculated from Eq. (\ref{eq:negotiationtruetime}). 
}
    \label{fig:negtime}
\end{figure}

\begin{figure}
    \centering
    \includegraphics[width=.8 \linewidth]{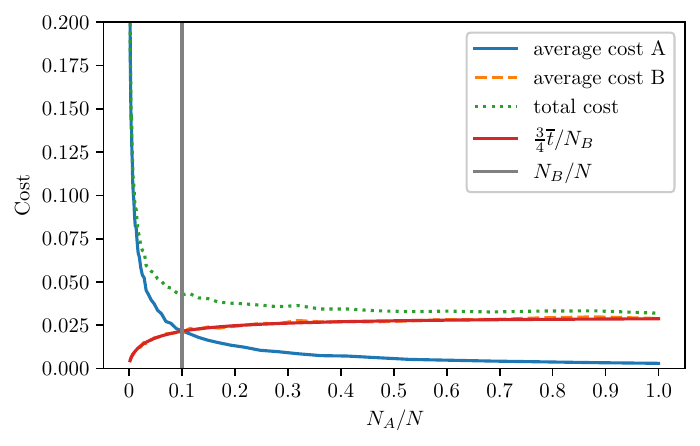}
    \caption{
Average over 1000 realization of the energy in the negotiation process with $N=5000$ total alternatives. We plot the energy of the two agents, extracted from a uniform distribution in $[0,1]$, against the number of known alternatives of $A$, with fixed total alternatives of $B$, that is $N_B=500$. We can observe that the increase of solutions for $A$ improves its standing at the cost of $B$ but the damage is bounded. Even if $A$ has all the information, $B$'s cost is bounded. Also the total cost is always decreasing, meaning that the game is a positive sum game when agents increase their knowledge of new alternatives. The cost for $B$ behaves as $3\bar t/(4N_B)$, where $\overline{t} $ is the average negotiation time $\overline{t}$. The factor $3/4$ accounts for the  fact that the negotiation ends with equal probability for both agents.  
    }
    \label{fig:energies}
\end{figure}

From the perspective of  player $A$, to accept $B$'s proposal at time $t$, the associated cost must be less than all $t$ proposal of $A$. This situation happens with probability $\left(\frac{t}{N_A}\right)$, as the proposal must land in the fraction of proposals that $A$ can accept, which is $t/N_A$. 
The probability that $B$'s proposal is not accepted is then $\left(1-\frac{t}{N_A}\right)^t$ as all previous proposals must not be acceptable by $A$. By symmetry we have that the probability that the negotiation time is greater than $t$ is  
\begin{equation}
    P(t>s) = \left(1-\frac{s}{N_A}\right)^s \left(1-\frac{s}{N_B}\right)^s .
    \label{eq:negotiationtruetime}
\end{equation}
In this argument there are no overlapping agreements $P_A\cap P_B = \emptyset$.  In the limit of large numbers $N_A,N_B>>1$ we obtain
\begin{equation}
P(t>s) \propto \exp\left\{-s^2\left(\frac{1}{N_A}+\frac{1}{N_B}\right)\right\} , 
\end{equation}
and the average time for a negotiation to end is
\begin{equation}
\overline{t} \approx \sqrt{\frac{\pi}{4}\left( \frac{1}{N_A}+\frac{1}{N_B}\right)^{-1}}\approx \sqrt{\frac{\pi}{4}\min{(N_A,N_B)}}  . 
\end{equation}
The time of negotiation does not depend on the distribution of energies but only on the capabilities of the agents, namely $N_A$ and $N_B$, as seen in Figure \ref{fig:negtime}. The functional expression shows that the negotiation process depends only on the agent with fewer known alternatives and the agent with more proposals must be patient. He must wait for a number of rounds  proportional to the square root of the total information of the other agent. In the seller and buyer comparison, the seller has to wait that the buyer exhaust its most preferred proposals before considering the offer of the seller acceptable.
Note that the total cost is bounded by the least knowledgeable agent, as seen in figure \ref{fig:energies}.


In this process privacy is necessary for fair behavior.  When neither has prior information about the other's preferences, then the best action is to truthfully declare the ordered list. If one agent has private information then the process breaks down. Strategic manipulation of alternatives becomes possible.

Let us assume that $A$ has all the information about the other party $B$. In this case $A$ knows all the alternatives and payouts of $B$. $A$ can find a set of proposals that $B$ will reject and obtain a lower cost in the negotiation process. $B$ is not aware of the untruthful behavior and the agreement ends in favor of $A$. 

This imbalance can be observed by the fact that irrelevant alternatives become available to one of the two parties. One agent can lie about its most preferred alternative at the expense of the uninformed agent.

We can quantify this effect by introducing a new parameter $l(s)$. It indicates the cumulative number of irrelevant proposals submitted up to time $s$. These alternatives are such that $B$ will not accept them, as they have higher cost than his true proposals. 

The probability for the process to not end at time $s$ can be computed as follows.
Agent $B$ will propose $s$ alternatives, therefore going $s$ steps lower in its preference list, meanwhile $A$ will have proposed $s$ alternatives of which $l(s)$ are irrelevant. In this case  $A$ has moved only $s-l(s)$ steps down in its preference list.  A proposal of $B$ is acceptable to $A$ only if it lands within the $s-l(s)$ proposals, which happens with probability $(s-l(s))/N_A$. By contract a proposal from $A$ is acceptable only with probability $s/N_B$. Note that we have assumed that $A$ gets information about $B$'s preferences only on his own alternatives $N_A$ and does not get additional information about his preferences $N_B$.

The probability distribution depends on the number of irrelevant proposals at time $s$, which has the form 
\begin{equation}
P(t>s)  = \left(1-\frac{s-l(s)}{N_A}\right)^{s}  \left(1-\frac{s}{N_B}\right)^{s-l(s)}    .
\end{equation}
Let us assume that now $A$ knows everything about $B$. This means that $l(s)=s-1$ if $s<N_A$ and  the equation reduces to
\begin{equation}
    P(t>s) = \left(1-\frac{1}{N_A}\right)^{s}  \left(1-\frac{s}{N_B}\right) ,
\end{equation}
and the average negotiation time shows a different scaling 
\begin{equation}
    \overline{t} \approx \left( \frac{1}{N_A}+\frac{1}{N_B}\right)^{-1}\approx\min(N_A,N_B)    .
\end{equation}
The negotiation continues until either $B$  proposes the best solution of $N_A$ ($N_A<<N_B$) or the initial proposal of $A$ becomes acceptable to $B$ ($N_A>>N_B$). In both cases the average cost is 
\begin{equation}
    \overline{E_A} \approx \frac{1}{N_A} \quad \overline{E_B} \approx \frac{\overline{t}}{N_B}  .
\end{equation}

The outcome is only favorable to $A$ as it obtains its most preferred alternative, whereas the cost for $B$ depends on the negotiation time, of the order $O(\min(N_A,N_B))$. 

In the buyer and seller example, the seller can leverage his knowledge about the buyer and misrepresent the item's properties, increasing its value. Such behavior is costly to the seller if the deception is detected, as he would lose its reputation and the ability to strike a deal. The buyer, having no information about the truthfulness of the seller, is not able to retaliate. 

If now $B$ also knows about $A$ preferences, the intermediate case, then the situation becomes more chaotic and difficult to treat. It depends on a case-by-case basis as each realization may show different behavior. Outcomes depend on the realized preferences, the information available to each agent, and the strategies used during negotiation. For example one agent may accept an irrelevant alternative due to limited information about the other agent's capabilities and strike a better deal than if both negotiate.

It is notable that the other limit, where agents have full information about each other, we recover an analytical result in the form of the negotiation process with known alternatives. It admits an efficient solution\cite{baybusinov2022negotiation} and there is no incentive to propose irrelevant alternatives as each agent can retaliate. The outcome process with full information is to negotiate starting from the best solution to the worst and reach an agreement as the first alternative proposed by both agents. The negotiated outcome can be characterized by the following  minimization\cite{brams2001fallback} \begin{equation}
    x_{neg} := \min_{x\in  P_A \cup  P_B} \max\left( U_A(x), U_B(x) \right) 
    ,
\end{equation}
if now $U_A(x)$ and $U_B(x)$ are a preference rather than costs and $U_A(x)$ is a natural number from $1$ to $N_A+N_B$.

Compared to the minimum of the total cost
\begin{equation}
    U_{min} = \min_{x\in P_A\cup P_B}\left(U_A(x)+U_B(x)\right) ,
\end{equation}
we can derive the following equation
\begin{equation}
    U_{min}\leq U_A(x_{neg})+U_B(x_{neg}) \leq 2U_{min} .
\end{equation}
This follows from the inequality $   (U_A(x)+U_B(x)) \geq   \max(U_A(x),U_B(x) )$. We can observe that the negotiated solution is at most twice as costly as the ground state solution. 

Summarizing privacy can lead to a negotiation process where agents truthfully propose from the best to the worst solution. The process optimizes information transmission and its duration is governed by the less-informed agent and so is the total cost.

Secondly we have discussed the instability of the negotiation when one side has information of the other agent. We have shown how irrelevant alternatives affect the negotiation process with a higher total cost and a longer negotiation time. We recover the initial negotiation process in the other limit, where  agents have now full information about each other's capabilities. The difference is that information is no longer asymmetric and both agents know all available agreements. This property admits a solution that can be bounded by the minimum of the social cost, showing an efficiency condition.

\section{Game Theory Application}

In this section we study how agents can collaborate by information transmission in a game-theoretic framework. Agents can act independently but their actions affect one another.   

We are interested in the amount of information transmitted to reach a solution close to the minimum of the social cost. Under the reasoning of the previous section we impose the privacy condition where the two parties have no information about each other's actions.

A simple class of games is tested against a negotiation process such that the Nash equilibrium\cite{li2024survey} and the minimum of the social cost are well defined. 
In its simplest form we consider a game defined by the following costs
\begin{equation}\begin{cases}
    C_A(a,b) = U(a) + D(b)\\
    C_B(a,b) = U(b) + D(a) 
    \end{cases}.
\end{equation}
$U(a)$ indicates the cost of the action $a$ of $A$, meanwhile $D(a)$ is the external cost caused by $A$'s action to $B$. The same structure is applied to the action $b$ of $B$ and the total cost is the sum of the actions and the damages, indicated by $C_A(a,b)$ and $C_B(a,b)$ respectively.
 
The Nash equilibrium can be easily computed in this game. Any agent can only minimize their own action, so equilibrium is when all choose the action that minimizes $U(\cdot)$.  Meanwhile the minimum of the social cost is the minimization of the sum $C_A(a,b)$+$C_B(a,b)$ which can be computed by computing the action for a player $a_0$ such that $U(a)+D(a)$ is minimized.

For example agent $A$ can represent a business that wants to minimize its total costs meanwhile agent $B$ is subject to the damages of $A$'s actions but can sue $A$. In these terms it can choose an action $b(a)$ so that $U(b(a)) = -D(a)$ and $D(b(a)) = D(a)$. The game results in the payouts 
\begin{equation}\begin{cases}
    C_A(a,b(a)) = U(a) + D(a)  \\
    C_B(a,b(a)) =  0
    \end{cases} ,
\end{equation}
and we can observe that agent $A$'s best strategy is to minimize the sum of $U(a) + D(a)$, leading to the Coase argument of Pareto efficiency.

Another example is Prisoner's Dilemma game, where agents can either collaborate or defect. Defection is represented by the best option of $U(a)$ but it creates the worst damage $D(a)$ for $B$. Collaboration instead is the second best choice for $U(a)$ with no damage to $B$.

This game structure is general enough to study a process of negotiation. Agents show their best actions first and then try to find a compromise that is acceptable to both. Unlike the model of the previous section agents show actions rather than complete agreements.

For simplicity let each agent have $N$ available actions. Each will show their best action first and then the second and so on. The actions $a_i$ and $b_i$, shown at time $i$, satisfy
\begin{equation}
    a_i: \min^i_{j=1,..,N} U(a_j) \quad  b_i: \min^i_{j=1,..,N} U(b_j) ,
\end{equation}
where we indicate $\min^k$ the k-th smallest value in a set. Note the Nash equilibrium is the starting point  $(a_1,b_1)$.

\begin{figure*}
    \centering
    \includegraphics[width=.45\linewidth]{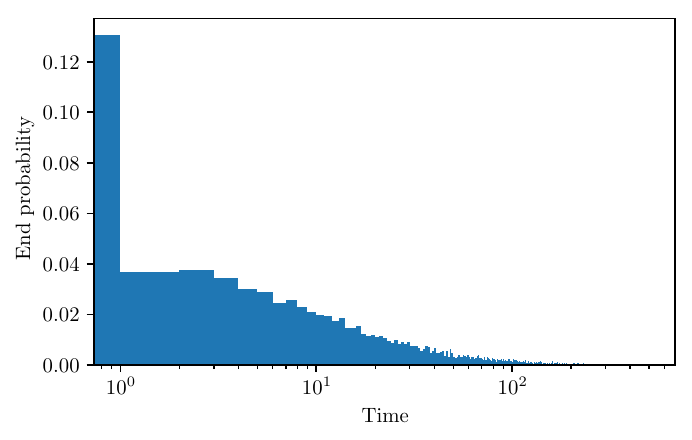}
    \includegraphics[width=.45\linewidth]{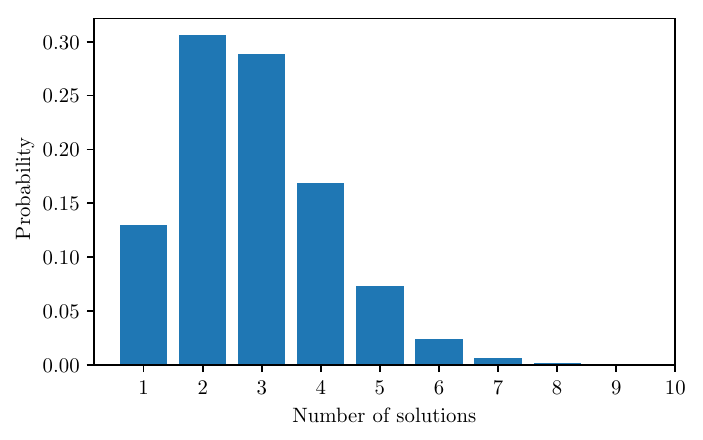}
    \caption{Simulations of the negotiation process for $N=10^3$ across $10^4$  realizations of the system. (left) Probability of the ending time, or amount of information sharing across for the Pareto solution derived from a negotiation process. We can observe a spike at Time zero, which indicates that the Pareto solution is equal to the Nash equilibrium, with a probability of 12\% for such case. (right) We plot the probability of having multiple negotiation processes for the same realization. We have that over 50\% of the cases have 2 to 3 possible solutions, as it becomes harder to find a better outcome at each subsequent solution.  }
    \label{fig:neg_solution}
\end{figure*}

\begin{figure}[t!]
    \centering
    \includegraphics[width=.8\linewidth]{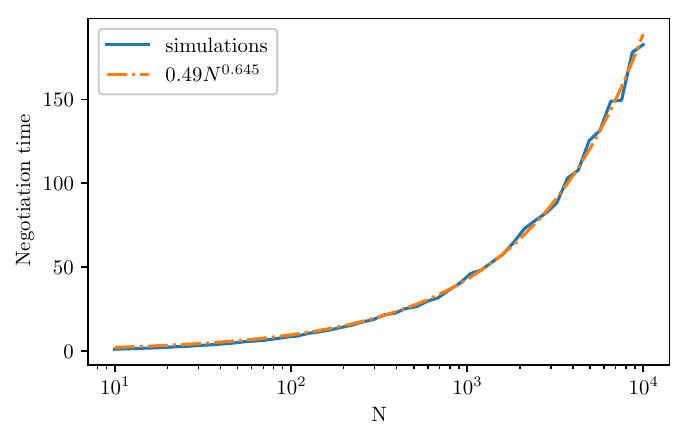}
    \caption{Simulations of the average negotiation time to reach Pareto efficiency as a function of the number of actions $N$. The dependency on $N$ can be represented by a power law fit with exponent $0.645$ which is larger than the $1/2$ in the negotiation process, mainly caused by the increase in phase space, as the total number of configurations are $N^2$. Analytical results can be found in \ref{appendix:A} for the exponent calculation.}
    \label{fig:time_increase}
\end{figure}

\begin{figure}[t!]
    \centering
    \includegraphics[width=.8\linewidth]{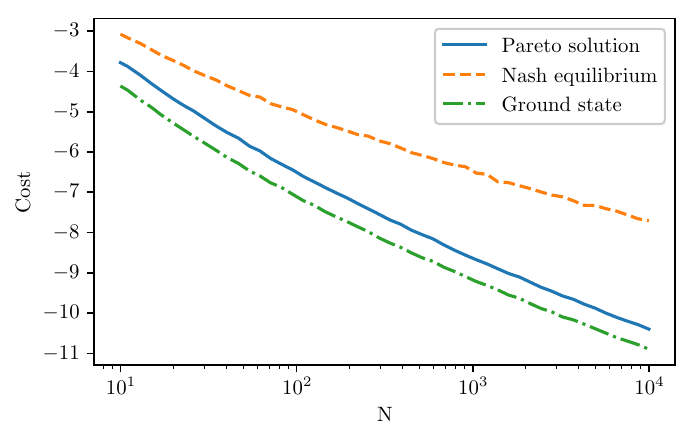}
    \caption{Simulations for the ground state, Pareto efficient solution and Nash equilibrium as function of the number of actions $N$. We plot the averages, although across samples there is a high variability due to the fluctuations in the damages.
    }
    \label{fig:Nscaling}
\end{figure}

In this process agents show information iteratively and stop when there is a better solution. As a stopping criterion we consider Pareto improvement, a solution that is better than the initial for both agents. In this case the initial solution is the Nash equilibrium. The Pareto efficient improvement is the set of actions $(a_i,b_j)$ such that
\begin{equation}
    \begin{cases}
        C_A(a_i,b_j) < C_A(a_1,b_1)\\
        C_B(a_i,b_j) < C_B(a_1,b_1)
    \end{cases}.
\end{equation}
and we can call $t=\max({i,j})$ the time to reach this solution. 
This negotiation process can be iteratively repeated until they exhaust all the information and the ending solution represents a Pareto-efficient outcome. This must coincide with the Coase argument and we are interested in the properties of such a process. Note that the Pareto efficient outcome depends on the initial state of the system and it may happen that the Nash equilibrium coincides with the Pareto efficient solution. 


We study the problem by simulations, where we iterate the negotiation process over many realizations of the costs and damages. We consider equally capable agents, that is each agent has $N$ actions, and each cost and damage are sampled from a Gaussian distribution. The Gaussian probability is chosen as we interpret the total cost as the sum of many random noise terms and information transmission allows for the system to decrease its total cost.

For a given realization of costs we apply an information sharing process between the two agents. At each time $t$ both agents share information about their $t$ most preferred actions and we determine whether it is possible to find a Pareto efficient outcome. If not the process goes to the next round and new actions are added. The process is also called fallback bargaining\cite{brams2001fallback}. 
If a better solution for both agents is found, then the negotiation stops and a new one starts at the new benchmark.  The subsequent negotiation tries to improve upon the found outcome. We iterate until all the information is exhausted and we calculate the average properties of the solutions. Note that the analysis is a posteriori, that is both agents must exhaust all information to be sure that there is no other solution.

Results can be observed in Figure \ref{fig:neg_solution}, where we can observe that the negotiation solution finds a solution within a small number of steps and that, on average, there are two to three solutions admissible. This means that the information sharing process has a fast convergence to a solution and it is not necessary to examine all possible configurations even if there are many actions.

The time of negotiation can be observed in Figure \ref{fig:time_increase} and it shows that the negotiation time increases approximately as a power of $N$ with an exponent of $4\sqrt{2}-5$. Analytical results are shown in  \ref{appendix:A} section for Gaussians of mean zero and variance one. Compared to the previous section a larger scaling exponent is found as there are now $N^2$ possible solutions.

In Figure \ref{fig:Nscaling}  we compare the Pareto efficient solution of the negotiation process to the minimum solution and the Nash equilibrium. We observe a systematic improvement over the Nash equilibrium. 

We expect this closeness to the ground state solution may be true in general. Using a heuristic argument, the negotiation process must explore many candidate configurations but which are already optimized for the costs $U$. Therefore it is not necessary to span across all actions, but only sufficiently close to reach a ground state solution. As the actions are already optimized for $U$ the time to optimize the damages $D$ is dependent on its convergence to the extreme statistics\cite{gumbel2004statistics}.  So we expect that the negotiation process may find a solution close to the ground state after a number of rounds that scales as a power of  $N$, taking less time than an exhaustive search. 

In summary we have observed that also in the case of a game theory framework there is an inherent benefit in revealing information about one's own available actions and solutions close to the ground state may be reachable without showing all the information of the two agents.

\section{Multi-Agent System }

In this section we examine how much a collaborative system can reduce its own cost relative to independent individual-cost minimization. We generalize the costs of the previous section to $m$ agents now. Each agent's total cost is defined as its own action and the sum of the external costs imposed by all other agents.  
Mathematically, we have that the cost for an agent $i$ is
\begin{equation}
   C_i(x_1,..,x_m) = U_{ii}(x_i) +
   \sum_{j\neq i }U_{ij}(x_j) .
\end{equation}

where $x_i$ is the action of an agent $i$ and the term $U_{ii}(x_i)$ is its action cost. The other terms in the sum represent the damages of the actions $x_j$ of the other agents.

The Nash equilibrium is defined by the action $y_i$ which minimizes its own cost
\begin{equation}
    y_i : \min_{x_i} U_{ii}(x_i)
        \, .
\end{equation}
Meanwhile in the collaborative system the action $z_i$ minimizes the total cost, that is 
\begin{equation}
    z_i : \min_{x_i}  \sum_{j=1}^m U_{ji}(x_i)  .
\end{equation}

We compare these two different regimes for the social cost,
\begin{equation}
    W(x_{1},..,x_m) = \sum_{i=1}^m C_{i}(x_{1},..,x_m)  .
\end{equation}

We examine the problem in the case of Gaussian costs. Let the costs $U_{ii}$ be generated by a Gaussian distribution with mean $\mu$ and standard deviation $\sigma$ and the damages $U_{ij}$ be generated by Gaussian distribution with mean $\nu$ and standard deviation $\eta$. Gaussian distribution is chosen for its additive property and its extreme statistics. The minimum of $N$ random normal variables has the following approximation\cite{david2004order}
\begin{equation}
\overline{  \min_{x_i=1,..N} U_{ii}(x_i)} = U_{ii}(y_i)\approx \mu - b_N \sigma  ,  
\end{equation}
where $b_N^2 = 2\log( N/\sqrt{2\pi })-2\log(\sqrt{2\log(N/\sqrt{2\pi})} )  $. The over line denotes the average over many instances.

The total cost is then computable in the two systems. 
In the rational agents system we have that 
\begin{equation}
\begin{split}
    W(y_{1},..,y_m) &= \sum_{i=1}^m U_{ii}(y_i) + \sum_{i\neq j } U_{ij}(y_j)=\\ 
    					&=  m\overline{U_{ii}(y_i)} + m(m-1)\overline{ U_{ij}(y_j)} =\\
    					&= m(\mu - b_N \sigma)+ m(m-1)\nu
\end{split},
\end{equation}
as the sum approaches its ensemble average. 

In the same fashion we obtain for the collaborative system the following cost
\begin{equation}
\begin{split}
	W(z_1,..,z_m) &=     m[ \mu + (m-1)\nu -\\
				&-  b_N \sqrt{\sigma^2 + (m-1)\eta^2 }    ]
\end{split} . 
\end{equation}
The difference from the independent-choice benchmark is the last term. This represents the fact that collaboration minimizes the sum of $m$ independent terms and with higher the variance resulting in a lower minimum.

The difference between them is
\begin{equation}
  m b_N\left( \sqrt{\sigma^2 + (m-1)\eta^2 }   - \sigma\right)  \approx  b_N m\sqrt{m-1}\eta ,
\end{equation} 
and we can observe a $\sqrt{m-1}$ dependence. The collaborative system can improve the cost per person with a factor that increases with system size.
The gain is in the optimization in the volatility which results in a size effect. Even if $\eta$ is small and $\eta=0$ the damages  over many individuals cumulate to an observable effect. The effect is slow as the square root scaling $m^{1/2}$  the relative increase in social cost is smaller and smaller. 

A notable feature is that these effects are not observable from pairwise interactions between agents. For any two agents the damage that can be observed is of the order $m^{-1/2}$ which is small in a large system. In this case an agent may prefer to act rationally and optimize its own cost rather than collaborate. A gain due to optimization of  its own action is observable, meanwhile a gain due to collaboration is difficult to quantify. 

The collaboration system actually improves the social cost with system size but it is only observable at a large scale. From the point of view of a single individual the damages are difficult to observe locally in a large system and thus it may lead to a stronger incentive to minimize individual costs.

\section{Application to the Matching Problem }

We apply these arguments to the matching problem\cite{fenoaltea2021stable}. We study how a process of negotiation is able to reach a solution close to the minimum of the social cost. 
We assume that the $2N$ agents are subject to the privacy condition and have only information about their preferences, that is they know only their best interests and have no information about the other agents' preferences. Here we are interested in the energy cost, that is how agents can attain a solution that is almost optimal. 
 
Mathematically we define each agent's preferences by an ordered list between the $2N$ agents encoded by a cost $\epsilon_{ij}$ for agent $i$ to be linked with agent $j$. The action of an agent is defined by a choice, $X_{ij}$, which is a binary variable. It is one when agent $i$ wants to be with agent $j$ and zero otherwise. If the choice is reciprocated by the other agent, a pairing is formed and the associated cost for agent $i$ is
\begin{equation}
    h_{ij} = \left(\epsilon_{ij}  - \frac{1}{2}\Delta \right) X_{ij} X_{ji}.
\end{equation}
$\Delta>0$ is a term that encourages agents to form couples.
We can observe that the total cost is represented as a Hamiltonian system by summing over all agents' costs
\begin{equation}
    H[\mathbf{X}] = \sum_{ij} \left( \epsilon_{ij} -\frac{1}{2}\Delta \right)  X_{ij} X_{ji} .
\end{equation}
As we are interested in a matching problem each agent selects one candidate, that is $\sum_{j} X_{ij}=1$.

In this framework we have reformulated the matching problem within a game-theoretic framework where the Hamiltonian $H[\mathbf{X}]$ acts as the total cost of the system. 

The basic process is the following. Initially, there are no pairs. Each agent proposes to its first-choice candidate. Each recipient compares an incoming offer with its own next proposed partner, and the recipient accepts if the incoming offer is better. Rejected agents will then move to the next candidate on their preference lists and the process continues until all the couples are formed.

If we assume that couples once formed cannot break up, the process so defined is equal to the negotiation process. An agent has $2N$ alternatives, the total amount of people he knows, and tries to find an agreement. As there are $2N$ people proposing the agent on average receives one proposal, mimicking the negotiation process. The time of negotiation is a representative of the the system and represents the mean-field limit of the matching problem\cite{zhang2001happier}. The probability of ending the negotiation at time $t$ is then\cite{baybusinov2022negotiation} 
\begin{equation}
    P(t) = \frac{t}{2N} e^{-t^2/4N} , 
\end{equation}
and the distribution of costs behaves as
\begin{equation}
    P(x) = \frac{x}{4N}e^{-x^2/4N} + \sum_{y=x}^{2N} \frac{y}{4N} e^{-y^2/{4N}},
\end{equation}
where $x$ is the energy cost of an individual.
On average the total cost behaves as
\begin{equation}
	\overline{H[\mathbf{X}_{neg}]} =   (2N)\overline{x} =\frac{3}{2} N  \sqrt{\pi N} ,
\end{equation}
meanwhile the ground state solution has the effective scaling\cite{baybusinov2026grand}
\begin{equation}
    \overline{\min_{\mathbf{X}}H[\mathbf{X}]} \propto N\sqrt{N}
\end{equation}
as we consider that costs are preference lists that have values in $\{1,..,N\}$.

It is notable that this process depends on the initial information of the agents. If half of the agents, $N$, have no information about the other agents the negotiation is similar to the Gale-Shapley algorithm\cite{fenoaltea2021stable}. 

We have that $N$ agents will propose from their best choice to the worst, and the other $N$ will select their preferred candidate from the proposals received, that is the proposals they receive. It is the asymmetry in information capabilities that changes the standing of an agent.
This explains the skewed results and may offer insights on a more  balanced distribution of matching costs.

The time of negotiation is indicative of the time required to reach a stable solution. We can see that in the Gale-Shapley algorithm the convergence is $O(\log(N))$, meaning there is no need for many proposals, meanwhile, if we want a more equitable marriage, both agents must have similar capabilities. In this case the convergence is in $O(\sqrt{N})$, and the final configuration requires more proposal rounds, which depends on the size of the population involved.

\section{Conclusions}

We have examined how information availability and information asymmetry affect bargaining and collective outcomes in several decision models. The analysis distinguishes information about an agent's own available actions from information about other agents' preferences. Under the prescribed negotiation protocols, sharing information about available actions can improve outcomes relative to independent cost minimization. Asymmetric access to preference information, however, can create opportunities for one agent to influence the negotiation in its own favor.
These effects concern both the costs of the resulting agreement and the amount of information exchanged before that agreement is reached. In the two-agent setting, we compare negotiated outcomes with the Nash equilibrium and the minimum-total-cost benchmark. The multi-agent extension examines how the potential benefit of coordination changes with system size, while the matching application explores the effect of a decentralized negotiation process on the social cost.

The framework suggests directions for studying decentralized artificial agents, particularly how they can exchange useful information without granting unrestricted access to their underlying preferences. Establishing incentive-compatible disclosure rules and quantifying the trade-off between information exchange, negotiation time, and collective cost would be important next steps.

\section{Declaration of generative AI and AI-assisted technologies in the manuscript preparation process.}
During the preparation of this work the authors used Astra 6 to compute the scaling exponent. After using this tool, the authors reviewed and edited the content as needed and take full responsibility for the content of the published article.

\appendix

\section{Negotiation time of Gaussian distributed costs}\label{appendix:A}
To obtain the scaling law for the negotiation time for Gaussian distributed costs we have resolved to use the OpenAI Astra agent, which gave the following result and we independently checked.

The main framework comes from the paper \cite{dombry2018probabilities}.
The quantity that can identify the time of negotiation is the probability of failure. This is defined as the probability that there is no better solution than the Nash equilibrium.  This happens when both the actions associated to the Nash equilibrium are also the minimum of the ground state solution, a concurrent extreme  

\begin{equation}
\begin{split}
    p_{fail} = Prob\Bigl( &a_1:= \min_{a=1,..,N}(U(a)+D(a)) \\
    & b_1:= \min_{b=1,..,N}(U(b)+D(b)) \Bigr) .
\end{split}
\end{equation}

As the two instances are independent we can calculate the probability of a single extreme then we can obtain $p_{fail}$. Let $q_N$ be the probability that $a_1:= \min_{a=1,..,N}(U(a)+D(a))$ happens. To do so it must happen that  $U(a_1) < U(a)\, \forall a\neq a_1$ and at the same time $ U(a_1)+D(a_1) < U(a)+D(a) \, \forall a\neq a_1$.

This condition has to be averaged over all realizations of the costs and we have the following form 

\begin{equation}
\begin{split}
   q_N&=N \int dP(\mathbf{U})dP(\mathbf{D}) \prod_{i=2}^N \theta\left( U(a_i)-U(a_1) \right)\cdot\\
    &\cdot\prod_{i=2}^N \theta\left( U(a_i)+D(a_i)-U(a_1)-D(a_1) \right) .
\end{split}
\label{eq:app:q_N}
\end{equation}
Where $dP$ represents the Gaussian measure and $\theta(x)$ is the step function. The factor $N$ accounts for the fact that the minimum $a_1$ can be chosen $N$ times.

By regrouping the factors we can see that equation (\ref{eq:app:q_N}) becomes

\begin{equation}
\begin{split}
    &q_N = N \int dudv \frac{e^{-(u^2+v^2)/2}}{{2\pi}}\cdot \\ 
    &\cdot \left( \int_{u}^\infty dU \int_{u+v-U}^\infty dV \frac{e^{-(U^2+V^2)/2}}{2\pi}     \right)^{N-1} .
    \label{eq:app:q_N2}
\end{split}    
\end{equation}
The integral is dominated by the term $N-1$ and a heuristic argument can provide the scaling. 
We divide the integral into two parts, where we have:
\begin{equation}
\begin{split}
& \int_{u}^\infty dU \int_{u+v-U}^\infty dV \frac{e^{-(U^2+V^2)/2}}{2\pi} =\\
&\int_{u}^\infty dU\frac{e^{-(U^2)/2}}{\sqrt{2\pi}}
\left(1 - \int_{-\infty}^{u+v-U} dV\frac{e^{-(V^2)/2}}{\sqrt{2\pi}} \right)=\\
&1- \Phi(u) -  \int_{u}^\infty dU \int_{-\infty}^{u+v-U} dV \frac{e^{-(U^2+V^2)/2}}{2\pi} . 
\end{split}
\end{equation} 
$\Phi(u)=\int_{-\infty}^{u}dz\frac{ e^{-z^2/2}}{\sqrt{2\pi}}$ is the cumulative distribution function.  The third term can be well approximated by assuming that the integration is over all values of $U$. This way the integration is the probability that $U+V<u+v$. As each term $U$ and $V$ are Gaussian the sum is also Gaussian with variance $\sigma'=2$. The total sum is then 
\begin{equation}
1-\Phi(u)-\frac{ \Phi\left((u+v)/\sqrt{2}\right)}{2} .
\end{equation} 
After exponentiation $1-x\approx e^{-x}$ we are left with a term 
\begin{equation}
\exp\left[-(N-1)\left( \Phi(u)+{ \Phi\left((u+v)/\sqrt{2}\right)}/2 \right) \right],
\end{equation}  
from equation (\ref{eq:app:q_N2}).
We can see that the integration over $u$ and $v$ must be done over the values where $ (N-1) \Phi(u)\approx 1$ and ${ (N-1)\Phi\left((u+v)/\sqrt{2}\right)}/2\approx 1$ for the integral to be non zero. 
The property $\Phi(x)\approx e^{-x^2}/x$ allows to retain only the exponent term to compute the solution $(u_0,v_0)$ that satisfy the maximum. Solving the maximum value the solution is found around the values
\begin{equation}
u_0 =-\sqrt{2\log(N)},
\end{equation} 
and
\begin{equation}
(u_0+v_0) =-2\sqrt{\log(N)} \rightarrow v_0 = -	(\sqrt{2}-1)\sqrt{ 2\log(N) }.
\end{equation} 
Equation (\ref{eq:app:q_N2}) can be computed by evaluating the integral at this limit and we can find
\begin{equation}
q_N \approx  N e^{-u_0^2/2}  e^{-v_0^2/2} = N^{-(\sqrt{2}-1)^2} 
\end{equation}

and the probability of failure is given by:
\begin{equation}
p_{fail} = q_N^2 \approx N^{-2(\sqrt{2}-1)^2} =N^{-6+4\sqrt{2}}
\end{equation}

From this quantity it is possible to recover the average time as we have the following relationships: 
\begin{equation}
\overline{t} = \sum_{t=1}^N Prob(t>s) \leq N p_{fail} \approx  N^{4\sqrt{2}-5} 
\end{equation}
In particular we can approximate the probability that the negotiation does not end as the probability of failure. The lower bound is computed by computing the probability of failure at time $t$ and approximate
\begin{equation}
    \overline{t} = \sum_{t=1}^N  Prob(t>s)  \geq \sum_{t=T}^N Prob(t>s) = \sum_{t=T}^N p_{fail}(t)
\end{equation}
where $p_{fail}(t)$ is the failure probability with $t$ events. as $p_{fail}(t)>p_{fail}$ we obtain the other limit
\begin{equation}
    Np_{fail} \geq \overline{t}\geq (N-T)p_{fail} \propto N^{4\sqrt{2}-5}
\end{equation}





\bibliographystyle{elsarticle-num} 
\bibliography{references}

@article{osborne1998games,
  title={Games with procedurally rational players},
  author={Osborne, Martin J and Rubinstein, Ariel},
  journal={American Economic Review},
  pages={834--847},
  year={1998},
  publisher={JSTOR}
}

@article{white2008prudence,
  title={Prudence in bargaining: The effect of uncertainty on bargaining outcomes},
  author={White, Lucy},
  journal={Games and Economic Behavior},
  volume={62},
  number={1},
  pages={211--231},
  year={2008},
  publisher={Elsevier}
}

@article{brams2001fallback,
  title={Fallback bargaining},
  author={Brams, Steven J and Kilgour, D Marc},
  journal={Group Decision and Negotiation},
  volume={10},
  number={4},
  pages={287--316},
  year={2001},
  publisher={Springer}
}

@article{hazon2024negotiation,
  title={Negotiation strategies for agents with ordinal preferences: Theoretical analysis and human study},
  author={Hazon, Noam and Erlich, Sefi and Rosenfeld, Ariel and Kraus, Sarit},
  journal={Artificial Intelligence},
  volume={327},
  pages={104050},
  year={2024},
  publisher={Elsevier}
}

@article{Nash1950Bargaining,
  author  = {Nash, John F., Jr.},
  title   = {The Bargaining Problem},
  journal = {Econometrica},
  volume  = {18},
  number  = {2},
  pages   = {155--162},
  year    = {1950},
  publisher = {The Econometric Society},
  doi     = {10.2307/1907266}
}

@article{anbarci1993noncooperative,
  title={Noncooperative foundations of the area monotonic solution},
  author={Anbarci, Nejat},
  journal={The Quarterly Journal of Economics},
  volume={108},
  number={1},
  pages={245--258},
  year={1993},
  publisher={MIT Press}
}

@article{cao2020merging,
  title={Merging game theory and control theory in the era of AI and autonomy},
  author={Cao, Ming},
  journal={National Science Review},
  volume={7},
  number={7},
  pages={1122--1124},
  year={2020},
  publisher={Oxford University Press}
}

@Article{dombry2018probabilities,
  title={Probabilities of concurrent extremes},
  author={Dombry, Cl{\'e}ment and Ribatet, Mathieu and Stoev, Stilian},
  journal={Journal of the American Statistical Association},
  volume={113},
  number={524},
  pages={1565--1582},
  year={2018},
  publisher={Taylor \& Francis}
}

@Book{gumbel2004statistics,
  title={Statistics of extremes},
  author={Gumbel, Emil Julius},
  year={2004},
  publisher={Courier Corporation}
}

@Article{li2024survey,
  title={A survey on algorithms for Nash equilibria in finite normal-form games},
  author={Li, Hanyu and Huang, Wenhan and Duan, Zhijian and Mguni, David Henry and Shao, Kun and Wang, Jun and Deng, Xiaotie},
  journal={Computer Science Review},
  volume={51},
  pages={100613},
  year={2024},
  publisher={Elsevier}
}

@Article{ventura2016pareto,
  title={Pareto efficiency, the Coase theorem, and externalities: A critical view},
  author={Ventura, Andrea and Cafiero, Carlo and Montibeller, Marcello},
  journal={Journal of Economic Issues},
  volume={50},
  number={3},
  pages={872--895},
  year={2016},
  publisher={Taylor \& Francis}
}

@Article{baybusinov2026grand,
  title={A grand-canonical solution to a class of random optimization problems},
  author={Baybusinov, Izat B and Fenoaltea, Enrico Maria and Han, Zhen and Zhang, Yi-Cheng},
  journal={Chaos, Solitons \& Fractals},
  volume={207},
  pages={118012},
  year={2026},
  publisher={Elsevier}
}

@Article{zhang2001happier,
  title={Happier world with more information},
  author={Zhang, Yi-Cheng},
  journal={Physica A: Statistical Mechanics and its Applications},
  volume={299},
  number={1-2},
  pages={104--120},
  year={2001},
  publisher={Elsevier}
}

@Article{crawford1982strategic,
  title={Strategic information transmission},
  author={Crawford, Vincent P and Sobel, Joel},
  journal={Econometrica: Journal of the Econometric Society},
  pages={1431--1451},
  year={1982},
  publisher={JSTOR}
}

@Article{powell2004knowledge,
  title={The knowledge economy},
  author={Powell, Walter W and Snellman, Kaisa},
  journal={Annu. Rev. Sociol.},
  volume={30},
  number={1},
  pages={199--220},
  year={2004},
  publisher={Annual Reviews}
}

@Article{manshaei2013game,
  title={Game theory meets network security and privacy},
  author={Manshaei, Mohammad Hossein and Zhu, Quanyan and Alpcan, Tansu and Bac{\c{s}}ar, Tamer and Hubaux, Jean-Pierre},
  journal={Acm Computing Surveys (Csur)},
  volume={45},
  number={3},
  pages={1--39},
  year={2013},
  publisher={ACM New York, NY, USA}
}

@book{david2004order,
  title={Order statistics},
  author={David, Herbert A and Nagaraja, Haikady N},
  year={2004},
  publisher={John Wiley \& Sons}
}

@Article{9681681,
  author={Liu, Shaoshan and Gaudiot, Jean-Luc},
  journal={Computer}, 
  title={Rise of the Autonomous Machines}, 
  year={2022},
  volume={55},
  number={1},
  pages={64-73},
  doi={10.1109/MC.2021.3093428}}

@Article{fi17040183,
AUTHOR = {Siam, Md Kamrul and Saha, Bilash and Hasan, Md Mehedi and Hossain Faruk, Md Jobair and Anjum, Nafisa and Tahora, Sharaban and Siddika, Aiasha and Shahriar, Hossain},
TITLE = {Securing Decentralized Ecosystems: A Comprehensive Systematic Review of Blockchain Vulnerabilities, Attacks, and Countermeasures and Mitigation Strategies},
JOURNAL = {Future Internet},
VOLUME = {17},
YEAR = {2025},
NUMBER = {4},
Article-NUMBER = {183},
URL = {https://www.mdpi.com/1999-5903/17/4/183},
ISSN = {1999-5903},
DOI = {10.3390/fi17040183}
}

@inproceedings{2010Boosting,
  title={Boosting and Differential Privacy},
  author={ Dwork, Cynthia  and  Rothblum, Guy N.  and  Vadhan, Salil P. },
  booktitle={51th Annual IEEE Symposium on Foundations of Computer Science, FOCS 2010, October 23-26, 2010, Las Vegas, Nevada, USA},
  year={2010},
  pages ={51-60},
}

@Article{1990The,
  title={The Knowledge Based Information Economy},
  author={ Eliasson, Gunnar  and Fölster, Stefan and  Lindberg, Thomas  and  Pousette, Tomas  and  Taymaz, Erol },
  journal={Working Paper Series},
  year={1990},
}

@Article{zhang2021more,
title={More than privacy: Adopting differential privacy in game-theoretic mechanism design},
author = {Zhang, Lefeng and Zhu, Tianqing and Xiong, Ping and Zhou, Wanlei and Yu, Philip S },
journal={ACM Computing Surveys (CSUR)},
volume={54},
number ={7},
pages={1--37},
year={2021},
publisher={ACM New York, NY, USA}
}

@Article{baybusinov2022negotiation,
  title={Negotiation problem},
  author={Baybusinov, Izat B and Fenoaltea, Enrico Maria and Zhang, Yi-Cheng},
  journal={Physica A: Statistical Mechanics and its Applications},
  volume={592},
  pages={126806},
  year={2022},
  publisher={Elsevier}
}

@incollection{akerlof1978market,
  title={The market for “lemons”: Quality uncertainty and the market mechanism},
  author={Akerlof, George A},
  booktitle={Uncertainty in economics},
  pages={235--251},
  year={1978},
  publisher={Elsevier}
}

@Article{holt2004nash,
  title={The Nash equilibrium: A perspective},
  author={Holt, Charles A and Roth, Alvin E},
  journal={Proceedings of the National Academy of Sciences},
  volume={101},
  number={12},
  pages={3999--4002},
  year={2004},
  publisher={National Academy of Sciences}
}

@Article{sutton1986non,
  title={Non-cooperative bargaining theory: An introduction},
  author={Sutton, John},
  journal={The Review of Economic Studies},
  volume={53},
  number={5},
  pages={709--724},
  year={1986},
  publisher={Wiley-Blackwell}
}

@Article{medema2020coase,
  title={The Coase theorem at sixty},
  author={Medema, Steven G},
  journal={Journal of Economic Literature},
  volume={58},
  number={4},
  pages={1045--1128},
  year={2020},
  publisher={American Economic Association 2014 Broadway, Suite 305, Nashville, TN 37203-2425}
}

@Article{deryugina2021environmental,
  title={Environmental applications of the Coase Theorem},
  author={Deryugina, Tatyana and Moore, Frances and Tol, Richard SJ},
  journal={Environmental Science \& Policy},
  volume={120},
  pages={81--88},
  year={2021},
  publisher={Elsevier}
}

@Article{farrell1987information,
  title={Information and the Coase theorem},
  author={Farrell, Joseph},
  journal={Journal of Economic Perspectives},
  volume={1},
  number={2},
  pages={113--129},
  year={1987},
  publisher={American Economic Association}
}

@Article{gupta2025more,
  title={More Information is Not Always Better: Connections between Zero-Sum Local Nash Equilibria in Feedback and Open-Loop Information Patterns},
  author={Gupta, Kushagra and Allen, Ross E and Fridovich-Keil, David and Topcu, Ufuk},
  journal={IEEE Control Systems Letters},
  year={2025},
  publisher={IEEE}
}

@Article{todd2007much,
  title={How much information do we need?},
  author={Todd, Peter M},
  journal={European Journal of Operational Research},
  volume={177},
  number={3},
  pages={1317--1332},
  year={2007},
  publisher={Elsevier}
}

@Article{dranove2003more,
  title={Is more information better? The effects of “report cards” on health care providers},
  author={Dranove, David and Kessler, Daniel and McClellan, Mark and Satterthwaite, Mark},
  journal={Journal of political Economy},
  volume={111},
  number={3},
  pages={555--588},
  year={2003},
  publisher={The University of Chicago Press}
}

@Article{fenoaltea2021stable,
  title={The stable marriage problem: An interdisciplinary review from the physicist’s perspective},
  author={Fenoaltea, Enrico Maria and Baybusinov, Izat B and Zhao, Jianyang and Zhou, Lei and Zhang, Yi-Cheng},
  journal={Physics Reports},
  volume={917},
  pages={1--79},
  year={2021},
  publisher={Elsevier}
}

@Article{kshetri2014big,
  title={Big data's impact on privacy, security and consumer welfare},
  author={Kshetri, Nir},
  journal={Telecommunications Policy},
  volume={38},
  number={11},
  pages={1134--1145},
  year={2014},
  publisher={Elsevier}
}

@Article{martin2017data,
  title={Data privacy: Effects on customer and firm performance},
  author={Martin, Kelly D and Borah, Abhishek and Palmatier, Robert W},
  journal={Journal of marketing},
  volume={81},
  number={1},
  pages={36--58},
  year={2017},
  publisher={SAGE Publications Sage CA: Los Angeles, CA}
}



\end{document}